\documentclass[11pt]{article}
\usepackage[margin=1.12in]{geometry}
\usepackage{amsmath,amssymb,amsthm,booktabs}
\usepackage[hidelinks]{hyperref}
\newtheorem{theorem}{Theorem}
\newtheorem{lemma}[theorem]{Lemma}
\newtheorem{proposition}[theorem]{Proposition}

\newcommand{\PP}{\mathbb P}
\newcommand{\Cov}{\operatorname{Cov}}
\newcommand{\Var}{\operatorname{Var}}

\title{Dependence range in invariant three-colourings\\of regular trees}
\author{Erik Aronesty\\[2pt]\small Independent researcher}
\date{}
\begin{document}
\maketitle
\begin{abstract}
We prove that an automorphism-invariant proper three-colouring of the infinite \(d\)-regular tree has dependence range at least four for \(d\ge3\), and at least eight for \(d\ge6\), whenever its dependence range is finite. A one-colour spectral test rules out every finite range for \(d\ge15\). The first bound follows from a local recolouring to two colours. For the second, binary-boundary forcing restricts the possible neighbourhoods of an edge, and an exact rational certificate combines these restrictions with path consistency and covariance inequalities. At range eight, a single marked-edge example shows that tests using the colour names can detect an obstruction missed by all colour-invariant star scores.
\end{abstract}

\section{How far does a three-colouring remember?}

Write \(T_d\) for the infinite \(d\)-regular tree. A random field \(X\) on its vertices is \(R\)-dependent if \(X|_A\) and \(X|_B\) are independent whenever the finite sets \(A,B\) have graph distance greater than \(R\). A proper three-colouring takes values in \(\{0,1,2\}\) and assigns distinct colours to the ends of every edge almost surely. Invariance throughout means invariance in law under every automorphism of the tree. The one-vertex probabilities of the three colours may differ.

\begin{theorem}\label{thm:main}
An invariant \(R\)-dependent proper three-colouring of \(T_d\) satisfies
\[
 R\ge4\quad(d\ge3),\qquad R\ge8\quad(d\ge6).
\]
\end{theorem}

A spectral test using just one colour rules out every finite range for \(d\ge15\) (Proposition~\ref{prop:degree}). For \(6\le d\le14\) this test allows equal colour densities, yet the certificate excludes every range through seven, already on \(T_6\).

On \(T_2=\mathbb Z\), Holroyd and Liggett constructed a stationary two-dependent three-colouring whose law is reversible \cite{HL}. On the infinite cubic tree, Akbari et al.\ construct an invariant finitely dependent proper four-colouring. More generally their construction uses \(d+1\) colours on \(T_d\) \cite[Corollary 1.3]{Akbari}. With three colours, Theorem~\ref{thm:main} gives a lower bound of four on the cubic tree's dependence range. Tim\'ar obtains range two on regular trees with a larger, degree-dependent palette \cite{Timar}. At range one, Liggett and Tang bound the number of colours on a star of infinite rays when every vertex has the same one-vertex colour distribution \cite[Theorem 1.2(2)]{LT}. A colouring restricted from \(T_d\) satisfies this marginal assumption by vertex transitivity and invariance, even when the three colour probabilities differ.

Degree six also appears in an entropy obstruction for factors of IID. For a factor of independent identically distributed labels on \(T_d\), the edge--vertex entropy inequality gives \(I(X_o;X_v)\le 2H(X_o)/d\) for neighbours \(o,v\) \cite{BGH}. If \(p\) is the vertex law, the product law \(p\otimes p\) assigns the off-diagonal mass \(1-\sum_i p_i^2\le2/3\). Properness and the log-sum inequality therefore give \(I(X_o;X_v)\ge\log(3/2)\), while \(2H(X_o)/d\le2\log(3)/d\). At \(d=6\) the bounds are incompatible. Whether every finitely dependent process on a regular tree is a factor of IID is a question of Lyons \cite[Question 2.2]{Lyons}.

Holroyd asked whether the infinite cubic tree admits any automorphism-invariant finitely dependent colouring \cite[Question 2]{Holroyd}. With the palette fixed to three colours, this existence question remains open for \(d=3,4,5\), and the lower bound here leaves range four undecided. Coiteux-Roy et al. prove a non-signalling locality lower bound for colouring finite trees \cite[Section 5.5]{NS}. Their model constrains output distributions across a family of input graphs. Here there is a single invariant law on \(T_d\), and its local marginals need not extend to a high-girth finite graph of chromatic number greater than three.

The degree-three bound needs only the recolouring argument in Section~\ref{s:force}. For degree six, Sections~\ref{s:edge}--\ref{s:cert} combine constraints from binary subtrees and eight-vertex paths on the same pair probabilities.

\section{Forcing and a two-colour obstruction}\label{s:force}

In an embedded complete binary tree of height \(h\), fix the colours of its leaves. We say the boundary \emph{forces \(i\)} if every proper extension to the binary tree gives the root colour \(i\). Sampled leaves always have at least one extension. Two children forced to distinct colours force their parent to the third. If a boundary forces the root, then the actual colours one level closer to the root do so as well: any alternative extension inside the closer boundary could be glued to the original exterior.

\begin{lemma}\label{lem:force}
Suppose \(d\ge3\) and \(2h+2>R\). At most one colour has positive probability of being forced by a height-\(h\) binary boundary. If \(2h+1>R\), no colour has positive probability of being forced.
\end{lemma}
\begin{proof}
Grow three binary trees outwards from three neighbours of a vertex, one in each branch. Leaves in different trees have distance \(2h+2\). The three boundary patterns are jointly independent (apply the definition to one leaf set and the union of the others), and invariance gives them the same distribution. If all three forcing colours had positive probabilities, the three neighbours could be forced to distinct colours, leaving the central vertex no choice.

If two different colours can be forced, grow two such trees outwards from the children of a new binary root. With positive probability the two children are forced to those two colours. The third colour is then forced at height \(h+1\), hence at height \(h\) by truncation. This contradicts the preceding paragraph. For the last assertion, grow two height-\(h\) trees outwards from the opposite ends of an edge. Their leaves are \(2h+1\) apart across the edge. If either endpoint could be forced to \(i\) with positive probability, independence would sometimes force both endpoints to \(i\).
\end{proof}

\begin{proof}[Proof of the first bound]
For \(R=3\) and \(h=1\), choose a colour \(c\) that has zero forcing probability. Almost surely no pair of neighbours anywhere forces \(c\), since there are countably many such pairs. At a vertex of colour \(c\), all its neighbours therefore have the same colour: two distinct neighbour colours would force \(c\). Recolour each \(c\)-vertex with the other available non-\(c\) colour. These vertices form an independent set and the result is a proper two-colouring. The rule is invariant and reads only the neighbours, so the new field is at most five-dependent. But along every even path its endpoints now agree, and along every odd path they differ. The distribution at both ends of any sufficiently long path must be the same product of one-vertex marginals, irrespective of parity. This is impossible. The argument includes smaller \(R\) by monotonicity.
\end{proof}

For \(h=2\), Lemma~\ref{lem:force} excludes height-two forcing at range four and allows at most one forcing colour at range five. The recolouring argument above requires an excluded colour at height one.

\section{What an edge can see}\label{s:edge}

Suppose an invariant seven-dependent colouring exists on \(T_6\). Apply Lemma~\ref{lem:force} with \(h=3\) and give the exceptional colour, if any, the name 0. This is a fixed naming of the law. Randomly permuting all colours by one common permutation could introduce long-range dependence.

For a directed edge \(u\to v\) record the largest height in \(\{0,1,2\}\) for which an outward binary tree rooted at \(u\), avoiding \(v\), forces \(X_u\). Height zero is automatic. For height one, the other five neighbours of \(u\) must contain both permitted colours. For height two, each of these colours must occur on an incoming edge of status at least one. The two child subtrees can be extended separately. A child forbids a proposed root colour precisely when its own allowed set is that singleton.

The \emph{type} \(s\) of a vertex consists of its colour \(i\) and two triples of counts, one for each other colour in increasing order, split by incoming status \(0,1,2\). The six counts sum to six. For \(i\ne0\) the two status-two counts cannot both be positive: choosing the corresponding children would force \(i\) at height three. Every star of positive probability is consequently among the \(1{,}134\) types obtained by enumerating these six counts with the restriction just given. Write \(\pi_s\) for their probabilities.

Distinguish one of the six incident edges uniformly. Its endpoint record retains the type, the opposite colour, the two directional statuses, and the number of the five remaining neighbours carrying the smaller permitted colour. All of these are determined by the type and the distinguished neighbour's colour and incoming status. If \(m\) neighbours of a star have that combination, the record has probability \(m\pi_s/6\). There are \(3{,}584\) records. Across an edge, colours and statuses must reverse. Give each compatible record pair \(a,b\), oriented with smaller centre colour first, a mass \(e_{ab}\) equal to its probability in that orientation at a fixed directed edge. Reversal preserves the law. These masses sum to \(1/2\), and their incident sums at either endpoint are the marked-record probabilities.

Let \(p_i=\PP(X_o=i)\), let \(J_k(i,j)\) be the ordered joint probability at distance \(k\), and put \(T=pp^{\mathsf T}\). All \(J_k\) are symmetric, have row sums \(p\), and agree with \(T\) for \(k>7\). Properness sets the diagonal of \(J_1\) to zero. We use three identities:
\begin{itemize}
\item \(J_1(i,j)\) for \(i<j\) sums edge masses with those centre colours.
\item Given neighbour counts \(n_i,n_j\) at one star, sampling two distinct positions contributes \(n_i(n_j-\mathbf1_{i=j})/30\) to \(J_2(i,j)\), averaged over the star law.
\item Let \(u_a,u_b\) denote the two empirical colour distributions on the five unmarked positions. Each pair contributes \(e_{ab}[u_a(i)u_b(j)+u_b(i)u_a(j)]\) to \(J_3(i,j)\). Sampling one position per side independently gives the product of the empirical frequencies for every fixed configuration. Invariance identifies the sampled path with a fixed length-three path.
\end{itemize}
Longer paths supply another consistency condition. Give each of the \(3\cdot2^7=384\) proper words of length eight its probability on a directed geodesic. The first and last seven letters have identical laws. At distance \(k\le7\), the first and \((k+1)\)-st letters, in uniformly random order, have joint law \(J_k\). These are linear equations in the word and pair probabilities.

\section{Spectral tests for local statistics}\label{s:ineq}

\begin{proposition}\label{prop:degree}
For \(d\ge15\) there is no finitely dependent invariant proper three-colouring of \(T_d\).
\end{proposition}
\begin{proof}
Choose a colour with density \(p\ge1/3\), and let \(Y\) be its centred indicator. Properness makes the events that two neighbours have this colour disjoint, so \(2p\le1\). The variance is \(c_0=p(1-p)>0\), and the neighbouring covariance is \(c_1=-p^2\).

Write \(A_d\) for the tree adjacency operator. By invariance and finite dependence the covariance kernel is a finite linear combination of distance matrices. Each distance matrix is a polynomial in \(A_d\) by counting path extensions, as detailed below for \(d=6\). Thus the covariance operator \(C\) is bounded, positive and commutes with \(A_d\). For the unit mass \(\delta_o\) at a vertex, set \(h=C^{1/2}\delta_o\). Then
\[
 \|h\|^2=c_0,\qquad
 \langle h,A_d h\rangle=\langle\delta_o,A_d C\delta_o\rangle=d c_1.
\]
Using the regular-tree norm \(\|A_d\|=2\sqrt{d-1}\) gives
\[
 \frac12\le\frac{p}{1-p}=\frac{|c_1|}{c_0}
 \le\frac{2\sqrt{d-1}}{d}.
\]
The last quantity is below \(1/2\) precisely when \(d^2>16(d-1)\), or \(d>8+4\sqrt3\) for \(d\ge2\). The first integer excluded is 15.
\end{proof}

The constant \(2\sqrt{d-1}/d\) is also the distance-one correlation bound of Backhausz, Szegedy and Vir\'ag for factors of IID \cite{BSV}. For a finite \(d\)-regular graph with least adjacency eigenvalue \(\lambda_{\min}\ge-2\sqrt{d-1}\), Hoffman's bound \(\chi\ge 1+d/|\lambda_{\min}|\) yields the same threshold for excluding three colours. This applies to nonbipartite Ramanujan graphs.

At degree six the upper bound is \(\sqrt5/3\), leaving room for the correlation \(-1/2\) of a colour of density \(1/3\). For a seven-dependent colouring, a radius-three star score has zero covariance beyond distance thirteen. For spectral background on invariant processes and factors of IID, see Backhausz and Vir\'ag \cite{BV}.

Let \(A\) be the adjacency operator of \(T_6\) and \(\rho=2\sqrt5\). Its spectrum is \([-\rho,\rho]\) \cite{Kesten}. The matrices of the distance relations are \(M_k(A)\), where \(M_0=1,\ M_1=x,\ M_2=x^2-6\) and \(M_{k+1}=xM_k-5M_{k-1}\) for \(k\ge2\), by counting one-step continuations. For an invariant scalar field with centred covariance \(c_k\) supported through distance \(D\), its covariance operator is
\(P(A)=\sum_{k=0}^{D} c_k M_k(A)\). Variances of finite linear combinations give positivity on finitely supported vectors. Boundedness and the spectral theorem give \(P(x)\ge0\) throughout the spectrum. 

Applying the test to a linear score on the three colours gives, for each sampled \(x\),
\begin{equation}\label{eq:colour}
 \operatorname{diag}(p)+\sum_{k=1}^7 M_k(x)J_k
 -\Big(\sum_{k=0}^7 M_k(x)\Big)T \succeq 0.
\end{equation}
A quadratic form of this matrix is a linear inequality in the entries of \(p,J_k,T\). We retain \(T\) as a separate variable and use its row sums and the linear inequalities \(T_{ii}-2zp_i\ge-z^2\) at specified rational \(z\), consequences of \(T_{ii}=p_i^2\).

\begin{lemma}\label{lem:score}
For any real function \(f\) on the star types and neighbours \(o,v\),
\[
 \left|\Cov(f(s_o),f(s_v))\right|\le \tfrac7{10}\Var(f(s_o)).
\]
\end{lemma}
\begin{proof}
The type reads a ball of radius three. Its score therefore has covariance support at most \(7+2\cdot3=13\). Let \(\mu\) be the root spectral measure of \(A\). Then \(\int P\,d\mu=c_0\) and \(\int xP\,d\mu=6c_1\) by taking the root diagonal entries of \(P(A)\) and \(AP(A)\).

Every polynomial \(P\ge0\) on \([-\rho,\rho]\) of degree at most 13 is a sum of terms \((\rho+x)u(x)^2\) and \((\rho-x)v(x)^2\) with \(\deg u,\deg v\le6\). Here is a short proof of this instance of the Markov--Luk\'acs representation. The even polynomial
\[
 (1+t^2)^{13}P\big(\rho(1-t^2)/(1+t^2)\big)
\]
is nonnegative on the line and has degree at most 26. Factoring over the complex numbers writes it as a sum of two real squares of degree at most 13 (each real root has even multiplicity). Averaging each square at \(t\) and \(-t\) gives the sum of the squares of its even and odd parts. They have the form \(a(t^2)^2\) and \(t^2 b(t^2)^2\) with \(\deg a,\deg b\le6\). Dividing by \((1+t^2)^{13}\) and substituting back yields the asserted representation, with positive constants absorbed into the squares.

By symmetry of \(\mu\) it suffices to test the weight \((\rho+x)d\mu\). Put \(\mu_j=\int x^j\,d\mu\) and \(w_j=\rho\mu_j+\mu_{j+1}\). Both seven-by-seven matrices
\[
 \big[(21/5)w_{i+j}\pm w_{i+j+1}\big]_{0\le i,j\le6}
\]
are positive definite. The verifier checks all seven rational elimination pivots for each sign at \(4.4721359\) and \(4.4721360\) in place of \(\rho\). These rationals bracket \(\sqrt{20}\) and the matrices are affine in this parameter. The moments count closed walks: start one walk at level zero, send it out by six choices there, and at positive levels send each walk inward by one choice or outward by five. The first even moments are \(1,6,66,876\). Thus \(|\int xP\,d\mu|\le(21/5)\int P\,d\mu\), giving the bound upon division by six.
\end{proof}

Write \(m=\sum_s\pi_s f_s,\ V=\sum_s\pi_s f_s^2,\ Q=2\sum_{ab} e_{ab}f_{s(a)}f_{s(b)}\). The lower half of Lemma~\ref{lem:score} says \(Q+\lambda V\ge(1+\lambda)m^2\) with \(\lambda=7/10\). For each rational anchor \(z\) we can therefore use
\begin{equation}\label{eq:tangent}
 Q+\lambda V-2(1+\lambda)zm\ \ge\ -(1+\lambda)z^2 .
\end{equation}
For fixed \(z\) the inequality is linear in the probabilities even when the colour densities and score means are unknown.

\section{An exact certificate for range seven}\label{s:cert}

To find effective star functions, the search grouped types by short summaries of their neighbour counts and examined scores on the resulting groups. For example, comparing the counts of the two permitted neighbour colours distinguishes which colour predominates around a vertex. For a candidate edge table one can look for a score whose values at adjacent vertices have especially negative correlation: with variance normalized to one, this minimizes a quadratic form on centred scores. Such a score suggests a new tangent inequality in \eqref{eq:tangent}. The certificate retains fifteen inequalities with nonzero weights, and records their integer score values and rational anchors so that the reader can check each one directly.

Marked records belong to one class when they agree on the two colours, the two directional statuses, the count of the smaller permitted colour among the five remaining neighbours, and all fifteen function values. There are 200 distinct score vectors. Compatibility across an edge depends only on the colours and statuses. The contributions to \(J_1,J_3\) and to every \(Q\) in \eqref{eq:tangent} are constant on each compatible pair of classes. We may therefore sum the endpoint marginal equations within each class and use the total mass on each class pair. The full star distribution still enters \(J_2\) and the one-vertex expectations.

\begin{center}
\begin{tabular}{lrr}
\toprule
 & Individual records & Grouped records\\
\midrule
Endpoint classes & \(3{,}584\) & \(1{,}264\)\\
Compatible pairs & \(105{,}385\) & \(12{,}488\)\\
\bottomrule
\end{tabular}
\end{center}

\begin{proof}[Completion of the proof of Theorem~\ref{thm:main}]
Write each linear constraint in the form \(a_r x=b_r\) or \(a_r x\ge b_r\). The file \texttt{anc/range7.json} specifies 1,395 nonzero row multipliers with common denominator \(10^9\), together with the score data. The inequalities have nonnegative multipliers. Thus every candidate law satisfies \(Cx\ge B\), where \(C=\sum_r y_r a_r\) and \(B=\sum_r y_r b_r\).

There is a second bound on the same quantity that uses only total masses. For each block of variables \(H\), let \(c_H\) be its largest coefficient in \(C\), including implicit zeros. Write \(e\) for the grouped edge block and \(w\) for the word block. The star, colour and word blocks each have mass one, the edge block has mass \(1/2\), and the upper triangle of each symmetric pair table has mass at most one. With \(J_8=T\), this gives
\[
 Cx\le U=c_\pi+c_p+\tfrac12 c_e+c_w+
             \sum_{k=1}^{8}\max(0,c_{J_k}).
\]
The fixed zero diagonal of \(J_1\) is omitted. The ancillary program reconstructs the rows, checks the signs, and evaluates the two sides by rational arithmetic. It verifies
\[
 B>238/10^6,\qquad U<23/10^6 .
\]
Since \(B>U\), no such law exists on \(T_6\). For \(d>6\), restrict the field to an embedded copy of \(T_6\). Distances are preserved, and every automorphism of the copy extends to the ambient tree by matching the isomorphic branches hanging from corresponding vertices. The restricted law would satisfy the same hypotheses.
\end{proof}

For reproduction, run \texttt{python3 anc/verify.py} from the source directory. It enumerates the admissible stars and paths, constructs the endpoint classes, checks the spectral moment bound, and prints \(B,U\) and their difference. All comparisons that decide the proof use exact numbers. The decimal output is for inspection. Verification requires only the Python standard library.

\paragraph{Replay using finite variance tests.}
The same multiplier list also gives a contradiction using only variances of finite linear combinations. For a radial vector \(a\) of finite support and a centred invariant field \(Y\) with covariances \(c_k\) at distance \(k\), put
\[
 q_k(a)=\frac{\sum_{u,v:\,\operatorname{dist}(u,v)=k}a_u a_v}
               {\sum_u a_u^2}.
\]
The variance of \(\sum_u a_uY_u\) gives \(\sum_k q_k(a)c_k\ge0\). Changing the sign of \(a_u\) on odd levels multiplies \(q_k(a)\) by \((-1)^k\). Starting from \(D_0 a=a\), \(D_1 a=Aa\), and \(D_2 a=A^2a-6a\), the distance actions obey \(D_{k+1}a=A D_k a-5D_{k-1}a\) for \(k\ge2\). On radial vectors, \(A\) acts by \(6a_1\) at the root and by \(a_{n-1}+5a_{n+1}\) at level \(n\ge1\), which makes every \(q_k\) an exact finite sum.

Fourteen vectors supported through level \(192\) have positive rational weights whose combination of \(q_0,\ldots,q_{13}\) is \((21/5,6,0,\ldots,0)\). Applying the sign change gives the other half of the score bound \(|c_1|\le(7/10)c_0\). Six more vectors, supported through level \(4096\), give finite variance inequalities for the centred colour contrasts. In the multiplier replay they replace the sampled polynomial rows and leave a rational gap \(B-U>6/10^5\). Run \texttt{python3 anc/verify.py --finite} to check both sets of radial vectors and the modified gap. It calls \path{anc/verify_finite_score_cap.py} to check the score bound. The \href{https://provetogether.org/problems/d19b8452-8444-4376-b258-e6f5b4478b04?proofs=all\#n-66aab53a-1f29-4550-8802-0ba861ea5897}{Lean formalization} proves the dependence-range lower bound on \(T_6\) using these finite tests.

\section{A labelled obstruction at range eight}

The forcing lemma still excludes every height-four forcing colour at range eight, since \(2\cdot4+1>8\). But it no longer singles out a colour at height three. We compare two kinds of scores on the same edge table: those that retain the colour names and those invariant under relabelling.

Consider the analogous stars with incoming status truncated at three. A star reads a ball of radius four, so under eight-dependence its score has covariance support through distance sixteen. In the local edge table studied here, thirteen types up to colour permutation have positive weight. Each type records the two count vectors for the permitted neighbour colours, with four entries for incoming statuses \(0,1,2,3\) in each vector. Each marked record also retains the opposite colour relative to the type and the two directional statuses, as in Section~\ref{s:edge}. Every score constant on these types up to relabelling satisfies
\[
 |\Cov(f(s_o),f(s_v))|\le (71/100)\Var(f(s_o)).
\]
This simultaneous check amounts to testing the two signs of a covariance matrix on the thirteen types, modulo constant functions. In particular the table passes the scalar spectral bound for every such score: the optimal degree-sixteen first-moment constant is between \(0.71\) and \(0.72\). These bounds follow from the moment test of Section~\ref{s:ineq}, using \(u^2+(20-x^2)v^2\) terms of degrees \(\deg u\le8,\deg v\le7\) for the even-degree interval representation. This representation follows by the same substitution and separation into even and odd parts as in Lemma~\ref{lem:score}.

For the strict lower endpoint, set \(H_{ij}=6(0.71)\mu_{i+j}-\mu_{i+j+1}\) for \(0\le i,j\le8\). Rational elimination gives eight positive pivots followed by a pivot between \(-422919\) and \(-422918\). Thus some square \(u^2\) violates the proposed bound at \(0.71\). At \(0.72\) all the required moment matrices are positive definite, a condition that persists in a neighbourhood of this value.

Can one assign colour names to the specified marked edge coupling so that it comes from an eight-dependent colouring? Suppose such a lift exists. Fix the indicator \(f\) of the 36 labelled types listed under \texttt{labelled\_event} in the ancillary file \texttt{coloring-\allowbreak radius-\allowbreak eight-\allowbreak score-\allowbreak certificate.json}. For each of the six deterministic permutations \(g\) of the colours, evaluate \(f\) on the relabelled colouring. Write \(m_g,V_g,Q_g\) for its mean, second moment and neighbouring product moment. Each deterministic relabelling preserves eight-dependence, so \(Q_g+\lambda V_g\ge(1+\lambda)m_g^2\) for \(\lambda=0.72\). With bars denoting arithmetic averages over the six permutations, Jensen's inequality gives
\[
 \overline Q+\lambda\overline V
 \ge (1+\lambda)\overline{m_g^2}
 \ge (1+\lambda)(\overline m)^2 .
\]
This step uses finite dependence only for the six deterministic relabellings.

The quotient data determine these averaged moments for \(f\). At a marked edge, specify the ordered colours of its two endpoints. This also fixes the third colour. On each side the verifier enumerates all assignments of the two neighbour count vectors consistent with the marked record. For each of the six ordered colour choices, every such assignment gives the same indicator value on that side. Hence the recorded coupling determines the averaged edge product, even if several labelled refinements are possible. The star masses likewise determine the orbit averages of \(f\) and \(f^2\).

The second example printed by \texttt{python3 anc/range8\_example.py} gives
\[
 \frac{\overline Q-(\overline m)^2}{\overline V-(\overline m)^2}
 \approx -0.94507 < -0.72 ,
\]
with positive denominator. This contradicts the averaged inequality for every lift of this marked coupling. Subtracting the mean of \(f\) on each star orbit gives correlation about \(-0.95257\), so the discrepancy persists in the part of the score that varies within colour orbits. The thirteen star masses alone leave the edge coupling unspecified. This excludes the specified edge coupling. The existence of an invariant eight-dependent proper three-colouring on \(T_6\) remains open.

\paragraph{AI-use disclosure.} The author directed interactive use of OpenAI Codex to explore proof approaches, develop and check the computational certificates and Lean formalization, and revise the exposition.

\end{document}